\documentclass[11pt]{article}
\usepackage[T1]{fontenc}
\usepackage{amsfonts,amsmath,amsthm,amssymb,dsfont,mathtools}
\usepackage[margin=1in]{geometry}
\usepackage{fullpage}
\usepackage{enumitem}
\usepackage{float,wrapfig}
\usepackage[linesnumbered,boxed,ruled,vlined]{algorithm2e}
\usepackage[colorlinks,citecolor=blue,linkcolor=blue,urlcolor=red,pagebackref]{hyperref}
\usepackage[capitalise]{cleveref}
\usepackage{url}
\usepackage{thmtools, thm-restate}
\usepackage{xcolor}
\usepackage{graphicx}
\usepackage{mathdots}
\usepackage[normalem]{ulem}
\usepackage{xspace}
\xspaceaddexceptions{]\}}
\usepackage{comment}
\usepackage{tabu}
\usepackage{framed}
\usepackage{subfigure}
\usepackage{tikz}
\usetikzlibrary{automata,arrows.meta}
\usepackage[usenames,dvipsnames]{pstricks}

\usepackage[mathlines]{lineno}
\usepackage{etoolbox}
\newcommand*\linenomathpatch[1]{%
  \cspreto{#1}{\linenomath}%
  \cspreto{#1*}{\linenomath}%
  \csappto{end#1}{\endlinenomath}%
  \csappto{end#1*}{\endlinenomath}%
}
\linenomathpatch{equation}
\linenomathpatch{gather}
\linenomathpatch{multline}
\linenomathpatch{align}
\linenomathpatch{alignat}
\linenomathpatch{flalign}
\theoremstyle{plain}
\newtheorem{theorem}{Theorem}[section]
\newtheorem{lemma}[theorem]{Lemma}

\crefname{observation}{Observation}{Observations}

\theoremstyle{definition}

\setlist[enumerate]{nosep, topsep=1ex}
\setlist[itemize]{nosep, topsep=1ex}
\setlist[description]{nosep}
\allowdisplaybreaks
\def\ShowAuthNotes{1}
\ifnum\ShowAuthNotes=1
\newcommand{\authnote}[2]{\ \\ \textcolor{red}{\parbox{0.9\linewidth}{[{\footnotesize {\bf #1:} { {#2}}}]}}\newline}
\else
\newcommand{\authnote}[2]{}
\fi

\newcommand{\eps}{\varepsilon}
\newcommand{\MM}{\mathrm{MM}}
\renewcommand{\Pr}{\operatorname*{\mathbf{Pr}}}

\newcommand{\Q}{\mathbb{Q}}

\renewcommand{\tilde}{\widetilde}

\newcommand{\caI}{\mathcal{I}}

\newcommand{\caL}{\mathcal{L}}

\title{A Note on NFA Acceptance}
\author{
Ce Jin\thanks{cejin@berkeley.edu. Supported by the Miller Research Fellowship at the Miller Institute for Basic Research in Science, UC Berkeley.}\\UC Berkeley}
\date{}

\begin{document}

\maketitle

\begin{abstract}
\emergencystretch=1em
We present a simple randomized algorithm that decides whether an $n$-state nondeterministic finite automaton (NFA) over a binary alphabet accepts a given length-$\ell$ string in $\tilde O(n^2\ell/\min\{n,\ell\}^\epsilon)$ time for some constant $\epsilon>0$. This refutes the NFA Acceptance Hypothesis introduced by Bringmann, Gr{\o}nlund, K{\"{u}}nnemann, and Larsen (ITCS 2024).

\textbf{AI disclosure:} The main result was initially discovered by GPT-6 Astra and later simplified by GPT-6.3 Astra, both without human input. 
The author rewrote the proofs to improve readability. The writing process was assisted by GPT-6.3 Astra and Claude Opus 5.5.
\end{abstract}

\section{Introduction}
\label{sec:intro}

A \emph{nondeterministic finite automaton (NFA)} is a tuple $M = (Q,\Sigma,\delta,s,F)$, where $Q$ is a set of $n$ states, $\Sigma$ is a finite alphabet, $\delta \subseteq Q\times \Sigma\times Q$ is the set of $m$ transitions, $s\in Q$ is the initial state, and $F \subseteq Q$ is the set of accepting states.
We say $M$ \emph{accepts} a string $x = x_1 \cdots x_\ell$ if there is a sequence of states $q_0,\dots,q_\ell$ (called an \emph{accepting run}) such that $q_0 = s$, $q_\ell\in F$, and $(q_{i-1},x_i,q_i)\in \delta$ for all $1\le i\le \ell$. See \cref{fig:nfa} for an example.
In the \emph{NFA acceptance problem}, we are given an NFA $M$ and a string $x$, and we want to decide whether $M$ accepts $x$.
(In \cref{sec:eps}, we discuss the extension to $\eps$-NFAs, which further allow $\eps$-transitions.)

\smallskip
\noindent\looseness=-1\textbf{Layered graph.}\enspace
This problem can be naturally viewed as reachability on an implicit directed layered graph. We use the following notation throughout: 
For each $a\in \Sigma$, let $A_a$ be the $n\times n$ Boolean matrix with $A_a[u,v] = 1$ if and only if $(u,a,v)\in \delta$.
The \emph{layered graph} $G$ of $M$ and $x\in \Sigma^\ell$ has vertex set $V = V_0 \sqcup \dots \sqcup V_\ell$, where each \emph{layer} $V_i = \{v_i : v\in Q\}$ is a copy of $Q$ (when the layer is clear from context, we identify $V_i$ with $Q$), and
the edges from $V_{i-1}$ to $V_i$ are given by the adjacency matrix $A_{x_i}$ for $1\le i \le \ell$ (see \cref{fig:layered}).
Let $X_i \subseteq V_i$ be the vertices reachable from $s_0$ in $G$, or equivalently, the states that $M$ can reach after reading $x_1 \cdots x_i$. Thus $M$ accepts $x$ if and only if $X_\ell \cap F \neq \varnothing$.

\begingroup
\setlength{\intextsep}{3pt}
\begin{figure}[H]
\centering
\setlength{\abovecaptionskip}{3pt}
\begin{minipage}[t]{0.355\linewidth}
\centering
\begin{tikzpicture}[>=Stealth,semithick,initial text={},initial distance=5mm,
    every state/.style={minimum size=6.3mm,inner sep=0pt},font=\small]
    \node[state,initial]   (s) at (0,0)       {$s$};
    \node[state]           (y) at (1.6,0.86)  {$y$};
    \node[state]           (z) at (1.6,-0.86) {$z$};
    \node[state,accepting] (f) at (3.2,0)     {$f$};
    \path[->] (s) edge[loop above] node {\texttt{0,1}} (s)
                  edge node[above] {\texttt{0}} (y)
                  edge node[below] {\texttt{1}} (z)
              (y) edge node[above] {\texttt{1}} (f)
              (z) edge node[below] {\texttt{0}} (f);
\end{tikzpicture}
\caption{An NFA $M$ with $F = \{f\}$ for the language $\{\texttt{0},\texttt{1}\}^* \{\texttt{01},\texttt{10}\}$. It accepts \texttt{1101} via the run $s,s,s,y,f$.}
\label{fig:nfa}
\end{minipage}\hfill
\begin{minipage}[t]{0.605\linewidth}
\centering
\begin{tikzpicture}[x=2.18cm,y=0.54cm,>=Stealth,font=\footnotesize,
    vertex/.style={circle,draw,semithick,minimum size=4.55mm,inner sep=0pt},
    reached/.style={fill=blue!17,draw=blue!40!black},
    other/.style={draw=black!55},
    arc/.style={->,semithick,black!65},
    run/.style={->,very thick,blue!45!black}]
    % The copies of s are reachable in every layer.
    \foreach \i/\ystyle/\zstyle/\fstyle in {
        0/other/other/other, 1/other/reached/other, 2/other/reached/other,
        3/reached/other/reached, 4/other/reached/reached} {
        \node at (\i,0.85) {$V_{\i}$};
        \node[vertex,reached] (s\i) at (\i, 0) {$s_{\i}$};
        \node[vertex,\ystyle] (y\i) at (\i,-1) {$y_{\i}$};
        \node[vertex,\zstyle] (z\i) at (\i,-2) {$z_{\i}$};
        \node[vertex,\fstyle] (f\i) at (\i,-3) {$f_{\i}$};
    }
    \foreach \i/\bit in {1/1,2/1,3/0,4/1}
        \node at (\i-0.5,0.85) {$x_{\i} = \texttt{\bit}$};
    \path[arc] (s0) edge (z1) (y0) edge (f1)
               (s1) edge (z2) (y1) edge (f2)
               (s2) edge (s3) (z2) edge (f3)
               (s3) edge (s4) (s3) edge (z4);
    \path[run] (s0) edge (s1) (s1) edge (s2) (s2) edge (y3) (y3) edge (f4);
\end{tikzpicture}
\caption{The layered graph $G$ for $M$ in \cref{fig:nfa} and $x = \nobreak\texttt{1101}$. The shaded vertices in $V_i$ form $X_i$.
The bold path $s_0 \to s_1 \to s_2 \to y_3 \to f_4$ gives the accepting run.}
\label{fig:layered}
\end{minipage}
\end{figure}
\endgroup

The textbook dynamic program computes the reachable sets $X_i \subseteq V_i$ using the recurrence
\begin{equation}
\label{eq:dp}
\begin{aligned}
X_0 &= \{s_0\}, \\
X_i &= N^+(X_{i-1})  \quad (1\le i\le \ell),
\end{aligned}
\end{equation}
where $N^+(S)$ denotes the set of out-neighbors of $S$ in $G$. Writing $m = |\delta|$ for the number of transitions, this takes $O(m\ell)$ time.

For \emph{sparse} NFAs, this textbook algorithm is conditionally near-optimal: Potechin and Shallit~\cite{PotechinS20} showed that when $m, \ell = \Theta(n)$, an $O(n^{2-\epsilon})$-time algorithm for any constant $\epsilon>0$ would refute the Orthogonal Vectors Hypothesis~\cite{Williams05}.\footnote{Given two sets $A, B \subseteq \{0,1\}^d$ of $n$ vectors each, the Orthogonal Vectors (OV) problem asks whether $\sum_{i=1}^d a_i b_i = 0$ for some $a\in A$ and $b\in B$.
The OV hypothesis states that for every constant $\epsilon>0$ there is a constant $c>0$ such that no $O(n^{2-\epsilon})$-time algorithm solves this problem for $d = c\log n$.}
They asked whether a polynomial speedup is possible for \emph{dense} NFAs.
Bringmann, Gr{\o}nlund, K{\"u}nnemann, and Larsen proposed the \emph{NFA Acceptance Hypothesis} stating that it is not possible \cite[Hypothesis~2.1 and Lemma~2.3]{BringmannGKL24}.
Concretely, the hypothesis states that when $\ell = \Theta(n)$ and $|\Sigma| = 2$ (so  $m\le |\Sigma| n^2 = O(n^2)$), NFA Acceptance cannot be solved in $O(n^{3-\epsilon})$ time for any constant $\epsilon>0$.

Potechin and Shallit~\cite{PotechinS20} showed a simple reduction from Triangle Detection on $n$-node graphs to NFA Acceptance in this regime (in fact, with $|\Sigma| = 1$). 
Given the (informal) belief that truly subcubic Triangle Detection requires fast matrix multiplication (FMM), this suggests that a refutation of the NFA Acceptance Hypothesis would likely require FMM-based techniques as well. 
Indeed, in nearly matrix multiplication time, one can solve the $|\Sigma| = 1$ case by computing the $\ell$-th power of the adjacency matrix via repeated squaring. But for $|\Sigma|\ge 2$, the same strategy requires computing the iterated matrix multiplication $A_{x_1} A_{x_2} \cdots A_{x_\ell}$, which seems difficult to significantly speed up.

Bringmann et al.\ \cite{BringmannGKL24} showed that the NFA Acceptance Hypothesis implies the Online Matrix-Vector Multiplication (OMv) hypothesis, which is the basis of many conditional lower bounds for dynamic problems~\cite{HenzingerKNS15}.\footnote{In the \emph{OMv problem},  we preprocess a matrix $M\in \{0,1\}^{n\times n}$ and then receive $n$ vectors in $\{0,1\}^n$ one at a time.
For each vector $x$, we must output $Mx$ over the Boolean semiring before receiving the next vector.
The OMv hypothesis states that no algorithm solves this problem in $O(n^{3-\epsilon})$ total time for any constant $\epsilon>0$.
}
Their reduction simply simulates the recurrence~\eqref{eq:dp} using a faster OMv algorithm, so it would give a faster \emph{online} NFA Acceptance algorithm that can output the reachable subset $X_i$ before receiving $x_{i+1}$.
(This reduction combined with the fastest known OMv algorithm of Larsen and Williams~\cite{LarsenW17} shows that binary NFA Acceptance in the $\ell = n$ regime can be solved in  $O(n^3/2^{\Omega(\sqrt{\log n})})$ time.)

\paragraph*{Main result.}
We show that the NFA Acceptance Hypothesis is false. 

\begin{theorem}
    \label{thm:nfa}
    There is a randomized algorithm that, given an NFA $M$ on $n$ states over an alphabet $\Sigma$ and a string $x$ of length $\ell\ge 1$, decides whether $M$ accepts $x$ in time $\tilde O(|\Sigma| n^2\ell/\min\{n,\ell\}^\epsilon)$ for some constant $\epsilon>0$.\footnote{The notation $\tilde O(f)$ denotes $O(f \operatorname{polylog} f)$.}
\end{theorem}
Our algorithm works in the standard word RAM model of $O(\log(n\ell|\Sigma|))$-bit words.
In the YES case, the algorithm can be easily modified to report an accepting run in the same running time.

The algorithm crucially uses the fact that the string $x$ is given offline, so it does not work in the online fashion as described earlier. 

Write $\MM(N_1,N_2,N_3)$ for the time to multiply an $N_1\times N_2$ matrix and an $N_2\times N_3$ matrix over the Boolean semiring.
The proof of \cref{thm:nfa} only needs a bound of the form $\MM(N,N,N) = O(N^{3-\gamma})$ for some constant $\gamma>0$, which already follows from Strassen's algorithm~\cite{Strassen69}.
Using the most recent bounds on rectangular matrix multiplication \cite{OpenAI26,Uznanski26},
the algorithm runs in $O(n^{2.799841})$ time in the regime of $\ell = n$ and $|\Sigma| = n^{o(1)}$.

In \cref{sec:eps}, we sketch how to extend \cref{thm:nfa} to $\eps$-NFAs.

\paragraph*{Future directions.} Under the NFA Acceptance Hypothesis, Bringmann et al.~\cite[Theorems~3.1 and~4.1]{BringmannGKL24} proved nearly tight lower bounds for
the Word Break problem~\cite{BringmannGL17} and the context-free language (CFL) reachability problem~\cite{KoutrisD23,Majumdar26}.
Given \cref{thm:nfa}, the natural next steps would be to obtain polynomial speedups for these problems as well.

\section{The NFA acceptance algorithm}
\label{sec:algorithm}
We use the layered graph $G$  and related definitions from \cref{sec:intro}.
Recall the vertex set of $G$ is $V = V_0 \sqcup \dots \sqcup V_\ell$, where $V_i = \{v_i : v\in Q\}$.
Our algorithm actually computes the reachable subsets $X_i \subseteq V_i$ for all $0\le i \le \ell$; this information immediately allows us to recover an accepting run (if one exists) in $O(n\ell)$ time by tracing backwards starting from any vertex in $X_\ell \cap F$.

\paragraph{Batching by symbols.}
The adjacency matrix between layers $V_{i-1}$ and $V_i$ is $A_{x_i}$, which is shared by all indices $i$ with the same symbol $x_i = a$.
This motivates the strategy of batching via fast matrix multiplication, which was already used in the \emph{nondeterministic} algorithm by Bringmann et al.~\cite{BringmannGKL24}.
As a simple example, suppose $a\in \Sigma$ and a set $\caI$ of pairs $(i,S)$ with $x_i = a$ and $S \subseteq V_{i-1}$ are given.
Then we can compute the out-neighbor sets $N^+(S) \subseteq V_i$ for all $(i,S)\in \caI$ in $\MM(|\caI|,n,n)$ total time, by multiplying the $|\caI|\times n$ matrix whose rows indicate $S$ with the $n\times n$ adjacency matrix $A_a$.

Naively applying this batching strategy to the recurrence \eqref{eq:dp} would require knowing $(i,X_{i-1})$ in advance, which is not compatible with the sequential nature of the recurrence.
So we need additional ideas.
Before introducing them, we first record the following batching lemma whose proof uses essentially the same argument as in the previous paragraph, except that (1) we additionally restrict to a subset $C$ of states, (2)  we enumerate all symbols $a\in \Sigma$ and sum up the time complexity, and (3) for reasons that will become clear later, we compute in-neighbors $N^-(\cdot)$ instead of out-neighbors.

\begin{lemma}
    \label{lem:batch}
    Let $C \subseteq Q$.
    Given a set $\caI$ of pairs $(i,S)$ with $1\le i\le \ell$ and $S \subseteq \{v_i : v\in C\}$, we can compute the in-neighbor sets $N^-(S) \subseteq V_{i-1}$ for all $(i,S)\in \caI$ in $O(|\Sigma|\, \MM(n,|C|,|\caI|))$ total time.
\end{lemma}

By iterating \cref{lem:batch}, we can perform batched graph traversal in the backward direction:
\begin{lemma}
    \label{lem:backward}
    Given a vertex subset $R \subseteq V$ and $t\ge 1$, we can compute, for each $v\in R$, the set of vertices that can reach $v$ in at most $t$ steps, in $O(|\Sigma| t\, \MM(n,n,|R|))$ total time.
\end{lemma}
\begin{proof}
Apply \cref{lem:batch} with $C = Q$ for $t$ rounds, starting from $\{v\}$ for each $v\in R$.
\end{proof}

To better take advantage of \cref{lem:backward}, we choose a small parameter $1\le t\le \min\{n,\ell\}$,
 and divide the input string $x = x_1 \cdots x_\ell$ into $O(\ell/t)$ contiguous \emph{blocks}, each of at most $t$ symbols. We will preprocess useful information within each block by batching many graph traversals, each of at most $t$ steps, via \cref{lem:backward}.
 We will then iterate over the blocks from left to right, and this information will help us speed up the simulation of the recurrence~\eqref{eq:dp} within each block.

\paragraph{Heavy and light vertices.}
We use a standard hitting-set argument.
We classify vertices as heavy or light according to their number of witnesses (i.e., reachable in-neighbors).

Choose a small parameter $1\le r\le n$.
For $1\le i\le \ell$, we call a vertex $v\in V_i$ \emph{heavy} if $|N^-(v) \cap X_{i-1}| > (3n/r)\ln(n\ell)$, and \emph{light} otherwise; a heavy vertex $v\in V_i$ necessarily belongs to the reachable subset $X_i$ by definition.

For each $i = 0,\dots,\ell-1$, let $R_i$ consist of $r$ vertices sampled uniformly and independently from $V_i$ with replacement.
Let $R = \bigsqcup_{i=0}^{\ell-1} R_i$.
For $1\le i \le \ell$, define \[ H_i = N^+(R_{i-1} \cap X_{i-1}) \subseteq X_i. \]

\begin{lemma}
    \label{lem:sampling}
    With probability at least $1-(n\ell)^{-2}$,  for all $1\le i\le \ell$, $H_i$ contains every heavy vertex in $V_i$.
\end{lemma}
\begin{proof}
For each heavy vertex $v\in V_i$, $\Pr[v\notin H_i]\le \exp(-r |N^-(v) \cap X_{i-1}|/n) \le (n\ell)^{-3}$. The claim follows by a union bound over all $n\ell$ vertices.
\end{proof}

\paragraph*{Finding the heavy vertices.}
Next, we describe how to compute $H_i$.
If we know which of the vertices in $R_{i-1}$ are reachable (i.e., in $X_{i-1}$), then we can easily compute $H_i$ by definition.
To obtain this reachability information, the idea is to route through the beginning layer of the block. 
This motivates the following preprocessing step for all the blocks, implemented via the batched backward graph traversal mentioned earlier:
\begin{lemma}
    \label{lem:sample-ancestors}
    For each block $x_{b+1} \cdots x_e$ and each $v\in R_{i-1}$ with $b<i\le e$, define $S_v$ as the set of vertices in the beginning layer $V_b$ that can reach $v$.

    We can compute $S_v$ for all $v\in R$ in $O(|\Sigma| t\, \MM(n,n,r\ell))$ total time.
\end{lemma}
\begin{proof}
Apply \cref{lem:backward} to compute, for every $v\in R$, the set of vertices that can reach $v$ in at most $t$ steps.
For $v\in R_{i-1}$, since $i-1-b<t$, $S_v$ is simply this set restricted to $V_b$.
\end{proof}

Then, assuming we know the reachable vertices in the beginning layer of a block, we can compute all the $H_i$ in that block:
\begin{lemma}
    \label{lem:compute-H}
    Let $x_{b+1} \cdots x_e$ be a block.
    Given $X_b$ and $S_v$ for every $v\in \bigsqcup_{i=b}^{e-1} R_i$, we can compute $H_{b+1},\dots,H_e$ in $O(nr(e-b))$ time.
\end{lemma}
\begin{proof}
For each $b<i\le e$ and each $v\in R_{i-1}$, we test whether $S_v \cap X_b \neq \varnothing$, which holds if and only if $v\in X_{i-1}$.
If so, we look up the adjacency matrix $A_{x_i}$ to find all the out-neighbors of $v$, and add them to $H_i$. 
This takes $O(nr)$ time per layer.
\end{proof}

%To complete $X_i$, it suffices to find the edges from $X_{i-1}$ to $V_i\setminus H_i$. 

\paragraph{Finding the reachable light vertices.}
After finding all the $H_i$ in a block, it remains to complete them to $X_i$ by finding the remaining reachable \emph{light} vertices of that block. This is summarized in the lemma below. 
The proof strategy is to bound the cost in terms of their number of witnesses, which we know is small, by a standard idea of fast matrix multiplication with grouping, where $1\le c\le n$ is a small  parameter controlling group size.

\begin{lemma}
    \label{lem:complete}
    Let $x_{b+1} \cdots x_e$ be a block and let $1\le c\le n$.
    Suppose $H_i$ contains every heavy vertex in $V_i$ for $b<i\le e$.
    Given $X_b$ and $H_{b+1},\dots,H_e$, we can compute $X_{b+1},\dots,X_e$ in time \[ O\left ( |\Sigma| \frac{n}{c}\, \MM(n,c,t) + \frac{n^2tc}{r}\log(n\ell) \right ). \]
\end{lemma}
\begin{proof}
Partition the states $Q$ into groups $C_1,\dots,C_{\lceil n/c\rceil}$, each of size at most $c$.
For each $b<i\le e$ and each group $C_j$, let $D_{i,j} = \{v_i\in V_i\setminus H_i : v\in C_j\}$,
which only contains light vertices by the assumption on $H_i$.
For each $1\le j\le \lceil n/c\rceil$, we apply \cref{lem:batch} with $C = C_j$ to compute $N^-(D_{i,j})$ simultaneously for all $b<i\le e$.
This gives, for each $i$ and each $u\in V_{i-1}$, the list $\caL_u$ of groups in layer $V_i$ containing at least one of $u$'s out-neighbors outside $H_i$.
Since $|C_j|\le c$ and $e-b\le t$, the total time of \cref{lem:batch} over all groups is $O(|\Sigma| (n/c)\, \MM(n,c,t))$.

Next, we sequentially compute $X_{b+1},\dots,X_e$ as follows.
To compute $X_i$, we initialize it to $H_i$. Then, 
for each $u\in X_{i-1}$, we scan each group $C_j$ in $\caL_u$ and add to $X_i$ every $v\in C_j$ with $A_{x_i}[u,v] = 1$.
This is correct since,  if $v\in X_i\setminus H_i$, then $v$ has an in-neighbor $u\in X_{i-1}$, and the group containing $v$ belongs to $\caL_u$ by the previous paragraph.

Now we bound the time complexity.
By disjointness of the groups, $|\caL_u|\le |N^+(u)\setminus H_i|$.
Thus, the number of group scans in layer $V_i$ is at most the number of edges from $X_{i-1}$ to $V_i\setminus H_i$; 
since each vertex in $V_i\setminus H_i$ is light, there can be at most $n \cdot (3n/r)\ln(n\ell)$ such edges.
As each scan takes $O(|C_j|) = O(c)$ time, summing over the at most $t$ layers gives the second term in the claimed running time.
\end{proof}

Now we are ready to state and analyze the main algorithm:
\begin{proof}[Proof of \cref{thm:nfa}]
Recall that we have tunable parameters $1\le t\le \min\{n,\ell\}$ and $1\le r,c\le n$.
Let $\lambda = \min\{n,\ell\}$, and let $t = c = \lfloor \lambda^\eta\rfloor$ and $r = t^2$ for a small constant $\eta>0$ to be determined.

The algorithm starts by sampling $R = \bigsqcup_{i=0}^{\ell-1} R_i$ as described earlier, and applying \cref{lem:sample-ancestors} to compute $S_v$ for every sampled vertex $v\in R$.

Then, process the blocks from left to right. 
Let $x_{b+1} \cdots x_e$ denote the block we are currently processing, with known reachable subset $X_b \subseteq V_b$ in the beginning layer.
We compute $H_{b+1},\dots,H_e$ by \cref{lem:compute-H} and then $X_{b+1},\dots,X_e$ by \cref{lem:complete}. Then proceed to the next block.
In this way we have computed $X_i$ for all $1\le i\le \ell$. We accept if $X_\ell \cap F \neq \varnothing$.
By \cref{lem:sampling}, the algorithm succeeds with probability at least $1-(n\ell)^{-2}$.

Summing over the $O(\ell/t)$ blocks gives a total running time of
\begin{equation}
\label{eq:time}
\tilde O\Biggl (
    \underbrace{\vphantom{\frac{n^2\ell c}{r}} |\Sigma| t\, \MM(n,n,r\ell)}_{\text{\cref{lem:sample-ancestors}}}
    + \underbrace{\vphantom{\frac{n^2\ell c}{r}} nr\ell}_{\text{\cref{lem:compute-H}}}
    + \underbrace{|\Sigma| \frac{n\ell}{tc}\, \MM(n,c,t) + \frac{n^2\ell c}{r}}_{\text{\cref{lem:complete}}}
\Biggr ).
\end{equation}

We only need the fact that $\MM(N,N,N) = O(N^{3-\gamma})$ for some constant $\gamma>0$ \cite{Strassen69}.
By blocking the matrices, we have $\MM(N_1,N_2,N_3) = O(N_1 N_2 N_3/L^\gamma)$ whenever $L\le \min\{N_1,N_2,N_3\}$.
This gives $\MM(n,n,r\ell) = O(n^2r\ell/\lambda^\gamma)$ and $\MM(n,c,t) = O(nct/t^\gamma)$.
Substituting these bounds into \eqref{eq:time}, we obtain a total running time of \[ \tilde O\left ( |\Sigma| n^2\ell \left ( \lambda^{3\eta-\gamma} + \lambda^{2\eta-1} + \lambda^{-\gamma\eta} + \lambda^{-\eta} \right ) \right ). \]
All four exponents are negative for $0<\eta<\min\{\gamma/3,1/2\}$, which proves \cref{thm:nfa}.
\end{proof}

For the regime of $\ell = n$ and $|\Sigma| = n^{o(1)}$, we use the latest rectangular matrix multiplication bound~\cite[Theorem~1.1]{Uznanski26}
$\MM(N^x,N^y,N^z) \le N^{(xy+yz+zx)^2/(4xyz)+o(1)}$ for fixed $x, y, z > 0$.\footnote{
\cite{Uznanski26}~bounds the rectangular matrix multiplication exponent over $\Q$, but the complexity also applies to Boolean products in the word RAM model (see, e.g.,~\cite[Appendix~A]{FominPS26}).}
Setting $t = \lceil n^{0.21} \rceil$, $c = \lceil n^{0.21274} \rceil$, and $r = \lceil n^{0.4128995} \rceil$ in \eqref{eq:time} gives $O(n^{2.799841})$ time.

\section*{Acknowledgements}
I thank Nick Fischer and Karol W\k{e}grzycki for encouraging me to write up this result.

\appendix
\section{Extension to \texorpdfstring{$\eps$}{epsilon}-NFAs (a proof sketch)}
\label{sec:eps}

In this section, we sketch how to extend our proof to $\eps$-NFAs.
An \emph{$\eps$-NFA} $M = (Q,\Sigma,\delta,s,F)$ is defined in the same way as an NFA, except that $\delta \subseteq Q\times (\Sigma \sqcup \{\eps\})\times Q$.
We say $M$ \emph{accepts} $x$ if, for some $p\ge 0$, there are transitions $(q_{j-1},a_j,q_j)\in \delta$ for $1\le j\le p$ such that $q_0 = s$, $q_p\in F$, and $a_1 \cdots a_p = x$, where $\eps$ denotes the empty string.

Let $E\in \{0,1\}^{Q\times Q}$ be the adjacency matrix of the $\eps$-transitions.
Without loss of generality, assume $E$ is strictly upper triangular; this can be justified by contracting strongly connected components, deleting $\eps$-self-loops, and sorting in topological order.
For $0\le i \le \ell$, add $u_i \to v_i$ to $G$ whenever $(u,\eps,v)\in \delta$.
Compute $X_0 \subseteq V_0$ by running a BFS from $s_0$. Then, we still have the property that $M$ accepts $x$ if and only if $X_\ell \cap F \neq \varnothing$.

Let $E^* = I + E + \dots + E^{n-1}$ be the transitive closure of $E$ over the Boolean semiring.

\begin{lemma}
    \label{lem:closure}
    Suppose $\MM(N,N,N) = O(N^{3-\gamma})$, $0<\gamma<1$.
    Given $E$ and a matrix $B\in \{0,1\}^{n\times k}$, we can compute $E^* B$ in $O(n^2k/\min\{n,k\}^\gamma)$ time.
\end{lemma}
\begin{proof}
Let $Q_1,Q_2$ be the first and second halves of $Q$. Let $Y = E^* B$, with $Y[Q_j]$ denoting the rows indexed by $Q_j$.
By considering how an $\eps$-path can cross from $Q_1$ to $Q_2$, we get \[ Y[Q_2] = E^*[Q_2,Q_2]\, B[Q_2] \qquad \text{and} \qquad Y[Q_1] = E^*[Q_1,Q_1] \bigl ( B[Q_1] + E[Q_1,Q_2]\, Y[Q_2] \bigr ). \]
We recurse first on $Q_2$, then on $Q_1$. 
Computing $E[Q_1,Q_2]\, Y[Q_2]$ takes $O(n^2k/\min\{n,k\}^\gamma)$ time, which is also the total time complexity by summing a geometric series.
\end{proof}

We modify the algorithm in \cref{sec:algorithm} as follows.
\begin{itemize}
    \item \textbf{Sampling.}
    For $1\le i\le \ell$, let $R_{i-1}$ consist of $r$ vertices sampled uniformly and independently from $V_{i-1}\sqcup V_i$ with replacement.
    Define $H_i = N^+(R_{i-1} \cap (X_{i-1}\sqcup X_i)) \cap V_i$.
    We say $v\in V_i$ is \emph{heavy} if $|N^-(v) \cap (X_{i-1}\sqcup X_i)| > (6n/r)\ln(n\ell)$, and \emph{light} otherwise. Then, \cref{lem:sampling} holds by the same proof.

    \item \textbf{Batched backward traversal.}
    For each block $x_{b+1} \cdots x_e$ and each $v\in R_{i-1} \cap V_j$ with $b<i\le e$,
    the indicator vector of $S_v$ in \cref{lem:sample-ancestors} is $E^* A_{x_{b+1}} E^* \cdots A_{x_j} E^* \mathbf{1}_v$ (just $E^* \mathbf{1}_v$ if $j = b$), where $\mathbf{1}_v$ is the unit vector at $v$.
    As in \cref{lem:backward}, we evaluate all products from right to left in at most $t$ rounds of multiplications by the $A_a$, interleaved with $t+1$ multiplications by $E^*$.
    Each multiplication by $E^*$ takes $O(n^2r\ell/\lambda^\gamma)$ time by \cref{lem:closure} with $k = r\ell$ and $\lambda = \min\{n,\ell\}$.

    \item \textbf{Finding the heavy vertices.}
    For $v\in R_{i-1} \cap V_j$, we have $v\in X_j$ if and only if $S_v \cap X_b \neq \varnothing$. In this case we add $N^+(v) \cap V_i$ to $H_i$ as in \cref{lem:compute-H}.

    \item \textbf{Finding the reachable light vertices.}
    In \cref{lem:complete}, we also apply \cref{lem:batch} with $E$ in place of $A_a$ to obtain the lists $\caL_u^\eps$ for $u\in V_i$.
    We initialize $X_i$ to $H_i$ and scan the groups in $\caL_u$ for each $u\in X_{i-1}$ as before.
    We then visit $u\in V_i$ in topological order, scanning the groups in $\caL_u^\eps$ if $u\in X_i$.
    We charge each scan to a distinct edge from $X_{i-1}\sqcup X_i$ to $V_i\setminus H_i$. There are at most $n \cdot (6n/r)\ln(n\ell)$ such edges.
\end{itemize}

\bibliographystyle{alphaurl}

\bibliography{main}

\end{document}